\documentclass[table,xcdraw,conference,a4paper,10pt]{IEEEtran}
\IEEEoverridecommandlockouts

\usepackage{cite}

\usepackage{amsmath,amssymb,amsfonts}
\usepackage{graphicx}
\usepackage{hologo}
\usepackage{threeparttable}
\graphicspath{ {./pic/}}
\usepackage{lscape}
\usepackage{comment}
\usepackage{wasysym}
\usepackage{textcomp}
\usepackage{color}
\usepackage{float}
\usepackage{multirow}
\usepackage{hhline}
\usepackage{subcaption}
\usepackage[font=small]{caption}
\usepackage{array}
\usepackage{tabularx}
\usepackage{tikz}
\usepackage{xcolor}
\usepackage{highlight}
\usepackage{array}
\usepackage{multicol}
\usepackage{collcell}
\usepackage[T1]{fontenc}
\usepackage{enumitem}
\usepackage{algorithm}
\usepackage{tikz}
\usetikzlibrary{snakes,arrows,shapes}

\usepackage[utf8]{inputenc}
\usepackage{fourier} 
\usepackage{array}
\usepackage{makecell}
\usepackage[english]{babel}
\usepackage[noend]{algpseudocode}

\algrenewcommand\algorithmicindent{0.6em}%
\usepackage{todonotes}
\usepackage{titlesec}
\usepackage{mathtools}

\usepackage{amsmath}
\usepackage{MnSymbol}
\usepackage{pifont}
 \usepackage{trace}
\usepackage{amssymb}
\usepackage{xcolor}
\usepackage{listings}
\usepackage{listings,color}
\usepackage{tablefootnote}
\usepackage{booktabs}

\usepackage{graphicx}
\usepackage{placeins} 

\usepackage{url}
\usepackage{hyperref}
\definecolor{darkgreen}{rgb}{0,0.5,0}

\usepackage[most]{tcolorbox}
\newcounter{wavenum}

\newcommand*{\clki}{
  \draw (t_cur) -- ++(0,.3) -- ++(.5,0) -- ++(0,-.6) -- ++(.5,0) -- ++(0,.3)
    node[time] (t_cur) {};
}

\newcommand{\nextwave}[1]{
  \path (0,\value{wavenum}) node[left] {#1} node[time] (t_cur) {};
  \addtocounter{wavenum}{-1}
}

\usepackage{setspace}
\newif\ifblind
\blindtrue

\usepackage{tikz}
\usepackage{pgfplots}
\pgfplotsset{compat=1.8}
\newcommand{\cellwidth}{5mm}%
\newcommand{\cellheight}{0.63em}%
\newcommand{\MinNumber}{0.0}%
\newcommand{\MidNumber}{0.5} %
\newcommand{\MaxNumber}{1.0}%

\newcommand{\mybox}[1]{%
\ifdim #1 pt > \MidNumber pt
            \pgfmathsetmacro{\PercentColor}{max(min(100.0*(#1 - \MidNumber)/(\MaxNumber-\MidNumber),100.0),0.00)} %
            \hspace{-0.33em}\colorbox{green!\PercentColor!yellow}{\parbox[][\cellheight][t]{\cellwidth}{\centering \footnotesize #1}}
        \else
            \pgfmathsetmacro{\PercentColor}{max(min(100.0*(\MidNumber - #1)/(\MidNumber-\MinNumber),100.0),0.00)} %
            \hspace{-0.33em}\colorbox{red!\PercentColor!yellow}{\parbox[][\cellheight][t]{\cellwidth}{\centering \footnotesize #1}}
        \fi}

\newcolumntype{R}{>{\collectcell\mybox}c<{\endcollectcell}}

\definecolor{vgreen}{RGB}{104,180,104}
\definecolor{vblue}{RGB}{49,49,255}
\definecolor{vorange}{RGB}{255,143,102}
\definecolor{backcolour}{rgb}{0.95,0.95,0.92}
\lstdefinestyle{verilog-style}
{
    language=Verilog,
    backgroundcolor=\color{backcolour},   
    basicstyle=\scriptsize\ttfamily,
    keywordstyle=\color{vblue},
    identifierstyle=\color{black},
    commentstyle=\color{vgreen},
    numbersep=9pt,
    tabsize=3,
    literate=*{:}{:}1
}

\lstdefinelanguage{SystemVerilog}{
  morekeywords={
    property, endproperty, assert, disable, iff, not,
    posedge, @(posedge)
  },
  sensitive=true,
  morecomment=[l]{//},
  morestring=[b]",
}

\makeatletter
\newcommand*\@lbracket{[}
\newcommand*\@rbracket{]}
\newcommand*\@colon{:}
\newcommand*\colorIndex{%
    \edef\@temp{\the\lst@token}%
    \ifx\@temp\@lbracket \color{black}%
    \else\ifx\@temp\@rbracket \color{black}%
    \else\ifx\@temp\@colon \color{black}%
    \fi\fi\fi
}
\makeatother

\IEEEoverridecommandlockouts
\begin{document}
\bstctlcite{IEEEexample:BSTcontrol}
\title{ReFuzzRTL: Fuzzing RISC-V RTL with Reinforcement Learning and Mined Assertions
}
\author{\IEEEauthorblockN{Mohammad Reza Heidari Iman$^1$$^,$$^2$, Oscar Francisco Lopez Carrasco$^1$, and Giorgio Di Natale$^1$\\
 $^1$Univ. Grenoble Alpes, CNRS, Grenoble INP*\thanks{* Institut National Polytechnique Grenoble Alpes}, TIMA, 38000 Grenoble, France\\
 $^2$Department of Information Technology, Uppsala University, Uppsala, Sweden\\
 \{oscar-francisco.lopez-carrasco, giorgio.di-natale\}@univ-grenoble-alpes.fr} mohammadreza.heidari.iman@it.uu.se
\vspace{-10pt}
} 

\maketitle

\begin{abstract}

Modern hardware verification faces escalating challenges as processor designs grow increasingly complex, with traditional verification approaches struggling to provide adequate design behavior coverage while maintaining efficiency. Random testing fails to systematically explore critical corner cases, whereas formal verification suffers from scalability limitations and requires significant manual effort. Furthermore, emerging machine learning-guided verification techniques are limited by the lack of high-quality assertion datasets and intelligent stimulus generation strategies.
This paper presents ReFuzzRTL, a reinforcement learning–based RTL fuzzing framework that combines intelligent mutation selection with adaptive assertion processing and validation. Our framework introduces two key innovations: (i) a Multi-Armed Bandit mutation engine (UCB1, $\varepsilon$-greedy) that dynamically optimizes stimulus generation, and (ii) a systematic assertion fault-tagging and filtering procedure that identifies potentially unreliable mined assertions. Together, these components enable adaptive mutation selection and provide complementary property-level validation during fuzzing. 
Evaluation on three RISC-V processor architectures (Boom, Rocket, and CVA6) demonstrates improvements in coverage and differential-mismatch detection efficiency, together with successful detection of all nine injected Hardware Trojans. In addition to immediate verification gains, ReFuzzRTL establishes an open research platform with automated reporting and standardized datasets to support future ML-assisted verification.
ReFuzzRTL thus advances RTL verification by delivering both practical improvements in fuzzing effectiveness and a long-term foundation for intelligent, data-driven hardware verification.

 
\end{abstract}

\IEEEpeerreviewmaketitle

\section{Introduction}
\label{sec:intro}
The verification of Register Transfer Level (RTL) designs remains one of the most complex challenges in modern CPU development. As architectures adopt increasingly sophisticated features, such as out-of-order execution, verification methodologies struggle to provide sufficient coverage within practical time constraints \cite{HeidariImanBook2025}.

Mainstream approaches like the Universal Verification Methodology (UVM) demand extensive manual effort and domain expertise~\cite{ieee1800uvm2020, IMMizerDSD2022}, while formal verification techniques suffer from state explosion in large-scale designs~\cite{clarke2001modelchecking, HeidariIman2025chaptverif, iman2026automatic}. Randomized testing, on the other hand, lacks the intelligence to systematically explore the design state space, frequently missing corner cases that trigger critical bugs~\cite{10.1145/3742875.3754691, bergeron2000testbenches, 10546519, 9599865}. In this paper, the term \textit{test} (and test generation) refers to input stimulus generation used for pre-silicon functional verification and fuzzing-based design exploration, rather than manufacturing or structural testing (e.g., ATPG or fault-based testing). 

Building upon this, recent research has explored machine learning (ML) for hardware verification, but progress is, among others, constrained by two persistent gaps: (i) the difficulty of obtaining high-quality labeled verification datasets, such as assertion sets, and (ii) the limited availability of adaptive test generation mechanisms that can effectively respond to coverage feedback and runtime behavior~\cite{survey_ml_verif}.

This paper introduces an enhanced RTL fuzzing framework that addresses both limitations. At its core is a novel mutation engine based on \textit{Multi-Armed Bandit (MAB) reinforcement learning (RL)}, enabling the fuzzer to dynamically select from a set of six different mutation strategies that have been implemented in the fuzzer—including Bit Flip, Byte Swap, Insert Constants, Delete Instructions, Duplicate Instructions, and Random Insert—based on observed rewards from bug discovery and coverage gains. This reinforcement-driven approach introduces a learning loop into the heart of test (stimulus) generation, prioritizing high-impact stimuli in real time.

Complementing this, the framework includes an \textit{assertion fault tagging system} that processes large-scale assertion datasets (over 383,000 assertions across three RISC-V architectures) using ISA–RTL differential validation. This procedure filters 21.3\% of the mined assertions as potentially unreliable based on their violation behavior during signature-matched ISA–RTL executions, while retaining the remaining assertions for subsequent runtime monitoring.

Therefore, our contributions in this paper include:
\begin{itemize}
    \item \textbf{MAB Based Mutator}: Intelligent mutation strategy selector using reinforcement learning–based UCB1 and $\varepsilon$-greedy (epsilon-greedy) algorithms with coverage and bug discovery rewards, improving fuzzing efficiency through adaptive exploration.
    \item \textbf{Assertion Mining and Verification}: ReFuzzRTL is, to the best of our knowledge, among the first frameworks to integrate assertion mining, fault‐tagging, and assertion‐based verification (ABV) directly into the RTL fuzzing loop. This enables not only the creation of assertions but also the automatic detection of assertion violations during fuzzing. This enables systematic fault-tagging and filtering of potentially unreliable assertions based on ISA–RTL signature agreement.
    \item \textbf{Cross-Architecture Validation}: Comprehensive evaluation across three RISC-V architectures with Hardware Trojan detection capabilities and systematic performance benchmarking.
    \item \textbf{Implementation-ready Enhancement}: A fully integrated RTL fuzzing system that demonstrates 
    improvements in coverage efficiency and differential-mismatch detection efficiency over the evaluated baseline. 
    \item \textbf{Research Platform Infrastructure}: An open-source fuzzing framework (ReFuzzRTL\footnote{https://github.com/MohammadRezaHeidariIman/ReFuzzRTL}) with a comprehensive execution reporting system, with CSV-based detailed analysis, automated high-quality report generation, and standardized data export for reproducible research.
\end{itemize}

The rest of this paper is organized as follows. 
Section~\ref{sec:related_work} discusses related work. 
Section~\ref{sec:method} describes the technical details of the ReFuzzRTL framework. 
Section~\ref{sec:experiment} presents the experimental evaluation and results. 
Section~\ref{sec:discussion} provides a discussion on implications, considerations, and potential future directions. 
Finally, Section~\ref{sec:conclusion} concludes the paper.

\section{Traditional and Emerging Techniques}
\label{sec:related_work}

\subsection{Hardware Verification Methodologies}

Hardware verification employs complementary approaches, including static (formal) verification, dynamic (simulation-based) verification, and assertion-based verification, whose properties can be evaluated through simulation or formal analysis~\cite{11595843, surveyAutomaticAssertion}.





Static verification provides mathematical guarantees through model checking, theorem proving, and equivalence checking, but suffers from state-space explosion and limited scalability in large industrial designs~\cite{HeidariImanBook2025}.

Dynamic verification, such as UVM or SystemVerilog testbenches, offers flexibility and functional coverage but requires extensive manual effort and cannot ensure exhaustiveness of the simulation environment~\cite{HeidariImanBook2025, RostamiIOLTS}.

Assertion-based verification complements both formal and simulation-based verification approaches \cite{HEIDARIIMAN2023104773}. However, the effectiveness of ABV depends heavily on the quality of assertions, and manually written properties are often costly, error-prone, and incomplete, motivating recent advances in automatic assertion mining~\cite{surveyAutomaticAssertion, HeidariIman2025MinimizationChapt}.

Intersections that bridge dynamic simulation and assertion-based verification represent a verification paradigm that remained with potential to explore. Recent advances in machine learning and adaptive test (stimulus) generation have demonstrated the benefits of guided fuzzing ~\cite{9519470, HFL, 291132}. However, these approaches remain limited due to challenges in differential testing reliability—i.e., the dependability of comparing RTL outputs against a reference model (e.g., an ISA simulator) that may itself contain discrepancies or undefined behavior~\cite{TheEmergenceOfHWFuzzing}. To address this underexplored area, our work integrates assertion mining and verification directly into fuzzing campaigns, thereby consolidating this intersection and enhancing the scalability and effectiveness of ML-guided RTL verification.


\subsection{Hardware Fuzzing Frameworks}
The concept of hardware fuzzing originates from software fuzzing methodologies, adapting the same principle of exploring the boundaries of a target with mutated test inputs to uncover corner-case failures. When applied to hardware, the process typically consists of three main phases: test generation, monitoring the design under test (DUT), and analyzing it for bugs or errors~\cite{TheEmergenceOfHWFuzzing}. However, unlike software fuzzers that identify crashes as indicators of failure, hardware fuzzing verifies the DUT’s behavior against golden reference models, such as ISA simulators, to detect mismatches or functional anomalies. 

Recent advances in hardware fuzzing have introduced several promising frameworks. 
\textit{RFUZZ}~\cite{8587711} pioneered coverage-guided fuzzing for RTL through FPGA-accelerated execution, introducing the mux-toggle coverage metric. However, this metric provides limited scalability and lacks sensitivity to temporal or clock-dependent behaviors. 
\textit{DiFuzzRTL}~\cite{9519470} addressed these issues by introducing register-sensitive differential checking between ISA models and RTL, enabling effective bug discovery in CPUs, though it still relies on static mutation strategies and software model dependability. 
\textit{TheHuzz}~\cite{280028} extended differential fuzzing with instruction-level generation and rich coverage metrics, uncovering software-exploitable vulnerabilities, but typical coverage levels remained below industrial expectations. 
\textit{Fuzzing Hardware Like Software}~\cite{281330} translated RTL into software models using Verilator to leverage AFL-based fuzzing, achieving strong coverage on IP blocks but remaining dependent on bus-specific harnesses.
RLFuzz~\cite{RLFuzz} applies deep reinforcement learning to guide hardware fuzzing and improve coverage and execution efficiency. In contrast, ReFuzzRTL employs lightweight Multi-Armed Bandit policies for adaptive mutation-strategy selection, together with assertion-assisted verification.


Furthermore, \textit{HyPFuzz}~\cite{291132} combined formal cover properties with fuzzing through hybrid scheduling, accelerating coverage and finding new vulnerabilities, yet remaining dependent on external formal engines for property evaluation.
More recently, \textit{FuzzWiz}~\cite{gadde2024fuzzwizfuzzingframework} presented an automated metamodel-driven hardware fuzzing framework that integrates software fuzzers with Verilator-based RTL translation, achieving up to 90\% line coverage, ten times faster than traditional simulation. While design-agnostic and scalable, it relies solely on software-level coverage and lacks differential validation capabilities.
Complementary trends emphasize richer feedback signals and white-box analyses: \textit{WhisperFuzz} targets timing vulnerabilities with microarchitectural introspection~\cite{298140}, and the \textit{Fuzzerfly Effect} study underscores the growing role of fuzzing for hardware memory safety~\cite{Fuzzerfly}. 

These frameworks highlight both the promise and the limitations of state-of-the-art hardware fuzzing. 
In particular, differential fuzzing approaches rely entirely on the correctness of the reference (ISA simulator). 
This dependency introduces reliability concerns: mismatches cannot automatically confirm whether the RTL or the ISA model is at fault, often requiring manual inspection of the specification. 
Moreover, such frameworks cannot easily detect side-channel or semantic violations beyond the scope of the ISA model.

\subsection{Machine Learning in Hardware Verification}

The application of machine learning to hardware verification has progressed from heuristic guidance to end-to-end learning loops that \emph{predict coverage} and \emph{prioritize high-yield tests}. 
Recent frameworks show that neural models can guide test (stimulus) generation effectively: 
HFL\cite{HFL} integrates a multi-head generator with a Long Short-Term Memory (LSTM) coverage predictor inside a Proximal Policy Optimization (PPO) style loop, learning instruction semantics to drive higher coverage with far fewer tests and revealing new bugs across RISC-V cores. Its reliance on predicted coverage signals and differential mismatches, without property oracles, can bias exploration and still requires manual mismatch triage. Stability and cross-ISA generalization also remain open concerns \cite{HFL}. 

\textit{Beyond Random Inputs}\cite{beyondRandom} introduces \textit{ChatFuzz}, an LLM with PPO based reinforcement learning to generate interdependent instruction sequences, yielding faster condition-coverage growth than prior fuzzers. However, it optimizes a single coverage signal under a differential testing oracle and still relies on manual mismatch triage, leaving property-level checking and broader generalization open challenges.

In addition, \textit{MABFuzz}~\cite{mabfuzz} leverages multi-armed bandit algorithms to adaptively prioritize test inputs based on coverage feedback, accelerating bug discovery while maintaining low computational overhead.
While MABFuzz primarily adapts test-input selection using coverage feedback, ReFuzzRTL applies MAB policies to mutation-strategy selection and complements differential checking with assertion-based property monitoring.

Exploration-exploitation methods (e.g., MAB) and learned coverage predictors align well with mutation strategy selection in fuzzing, offering adaptivity with lower overhead than full RL while complementing advances in feedback signals and checking mechanisms.
In this paper, \textit{ReFuzzRTL} addresses mentioned shortcomings by integrating \textit{adaptive mutation selection} via \textit{Multi-Armed Bandits} with \textit{assertion-based verification}, adding complementary property-level validation alongside ISA–RTL differential checking and filtering mined assertions that are identified as potentially unreliable.

\section{Methodology}
\label{sec:method}

\subsection{Framework Architecture}

\begin{figure*}[!t]
  \centering
  \includegraphics[width=0.86\textwidth,keepaspectratio]{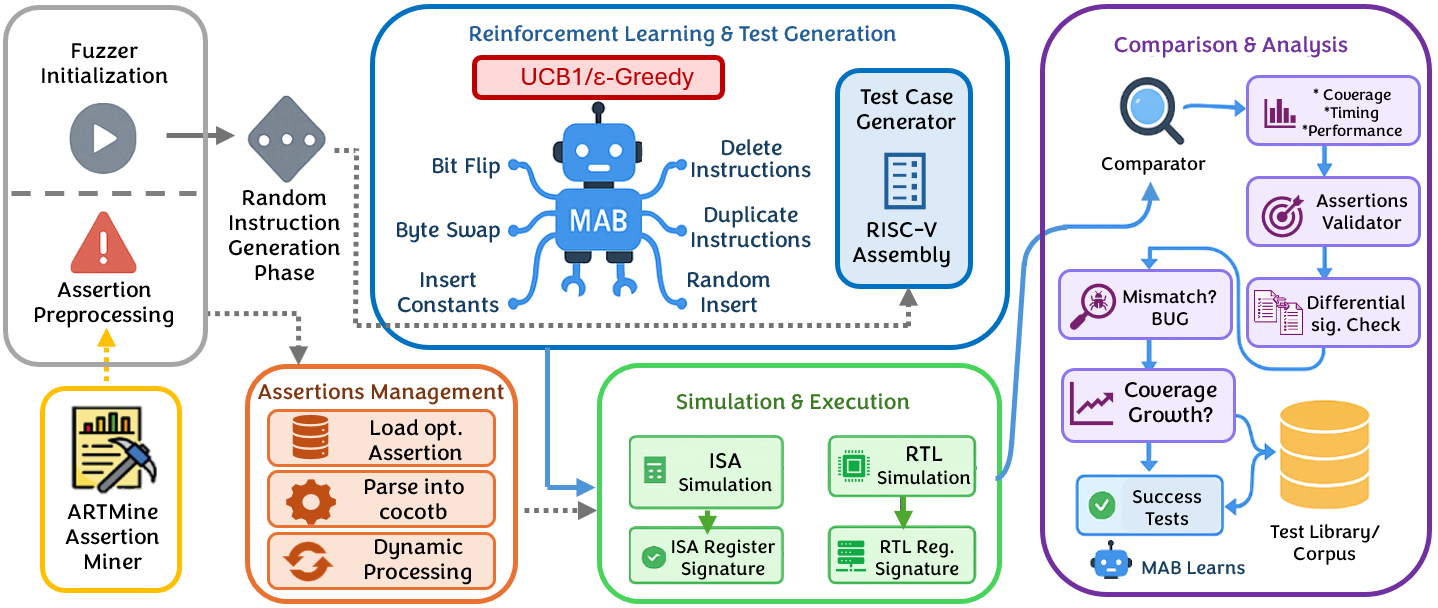}
  \caption{Overall Framework of RefuzzRTL.}
  \label{fig:framework_overview}
\end{figure*}

In this section, we present ReFuzzRTL, our reinforcement learning-based RTL fuzzing framework that builds on the ISA–RTL differential testing paradigm and register-sensitive coverage guidance, while introducing two novel components: (i) a bandit-driven mutation engine (UCB1/$\varepsilon$-greedy) and (ii) an assertion-based validation system with fault tagging and clean-dataset generation, using prior RTL simulation trace data collection. 
Figure~\ref{fig:framework_overview} illustrates the general architecture and data flow of ReFuzzRTL.

\FloatBarrier

The framework begins with random instruction generation and a selected mined assertion set as input. 
After the random instruction generation phase, the Multi-Armed Bandit algorithm drives the test (stimulus) generation process, applying different mutation strategies to produce more effective RISC-V assembly test cases. 
These tests are executed in parallel on both the ISA reference model (ISA Simulation) and the RTL design (RTL Simulation), while the assertion processing stage dynamically validates properties. 
The outputs of this process include coverage and efficiency metrics, bug reports from differential mismatches, assertion violation statistics, and optionally, structured datasets (e.g., per-run fuzzing campaign or per-iteration logs) when dataset generation is enabled in the fuzzer's configuration. Together, these results are stored in the evolving corpus and exported in standardized formats, enabling efficient verification process. The current implementation targets RISC-V processors; however, the MAB-based mutation-selection and assertion-validation mechanisms could be adapted to other processor ISAs by integrating suitable instruction generators and reference models.

Therefore, the framework operates through five components:

\textbf{1. Fuzzer Initialization \& Input Processing}: The system begins with random test (stimulus) case generation and assertion preprocessing (shown in the left box of Figure~\ref{fig:framework_overview}). Assertions are obtained through the ARTMine\cite{ARTmine} assertion miner, which extracts properties from RTL simulation traces. The preprocessing component then parses mined assertions into cocotb-compatible format and dynamically selects optimized assertion sets based on the target DUT, prioritizing clean assertions when available. It should be noted that the framework is able to work properly without the ARTmine's assertions, and these assertions only add an additional verification layer to the framework.

\textbf{2. Reinforcement Learning \& Test Generation}: After the random instruction generation phase (initial exploration), the MAB controller (blue section in Figure~\ref{fig:framework_overview}) applies reinforcement learning algorithms (UCB1 or $\varepsilon$-greedy) to select from six mutation strategies: Bit Flip, Byte Swap, Insert Constants, Delete Instructions, Duplicate Instructions, and Random Insert. The selected strategy generates RISC-V assembly test cases that are processed into executable format.

\textbf{3. Assertion Management}: Before and during execution, the assertion system dynamically manages the loaded properties. It processes assertions produced by ARTmine through controlled validation runs, fault-tags potentially unreliable assertions, and prepares a filtered assertion set for each target DUT. During subsequent RTL simulation, it monitors the retained assertions and records their violations.


\textbf{4. Simulation \& Execution}: Generated tests execute in parallel on both ISA simulators and RTL hardware simulation (green section in Figure~\ref{fig:framework_overview}), with the assertion management system continuously monitoring property violations during RTL execution.

\textbf{5. Comparison \& Analysis}: The differential checker in ReFuzzRTL (purple section in Figure~\ref{fig:framework_overview}) compares ISA and RTL signatures to detect mismatches, validates assertion results, tracks coverage growth, and feeds results back to the corpus and MAB reward system.


In the following subsections, more technical details of these components in ReFuzzRTL are presented.
\subsection{Reinforcement Learning and Test Case Generation (MAB Mutator)}

One of the core innovations in ReFuzzRTL lies in applying MAB algorithms to mutation strategy selection in real time. As detailed in Figure~\ref{fig:mab_architecture}, our implementation features six distinct mutation strategies, each representing an "arm" in the bandit problem, with rewards based on coverage increase and bug discovery. In the following, we present more details of these different mutation strategies.

\subsubsection{MAB Mutation Strategies}

The six mutation strategies are designed to support exploration of different possible instruction states and mutation actions, covering the critical mutation types that can lead to hardware faults, while maintaining computational efficiency. The strategy selection is based on the following three design principles, and is aligned with the systematic coverage of hardware vulnerability classes identified in the literature\cite{9519470, 8587711}, with each strategy targeting different classes of vulnerabilities: (i) \textit{complementary coverage} - each strategy explores different aspects of the instruction space without significant overlap, (ii) \textit{hardware-specific targeting} - strategies specifically address processor design vulnerabilities (decode logic, pipeline management, data paths), and (iii) \textit{computational tractability} - all strategies can execute efficiently within the fuzzing loop without excessive overhead.

Therefore, our mutation strategies that target different aspects of hardware behavior are as follows:

\begin{enumerate}
\item \textbf{Bit Flip Strategy}: Performs low-level bit manipulations in instruction encodings to test decode logic robustness.
\item \textbf{Byte Swap Strategy}:  Rearranges the order of bytes within instructions to detect inconsistencies. 
\item \textbf{Insert Constants Strategy}: Adds constant-loading instructions to test data path handling and immediate value processing.
\item \textbf{Delete Instructions Strategy}: Removes instructions to create unusual control flows and test boundary conditions.
\item \textbf{Duplicate Instructions Strategy}: Repeats existing instructions to test pipeline and resource management.
\item \textbf{Random Insert Strategy}: Generates completely new instruction sequences to explore unexpected operation combinations.
\end{enumerate}



\subsubsection{Strategy Selection and Instruction Generation}

\begin{figure*}[!t]
    \centering
    \includegraphics[width=0.8\textwidth]{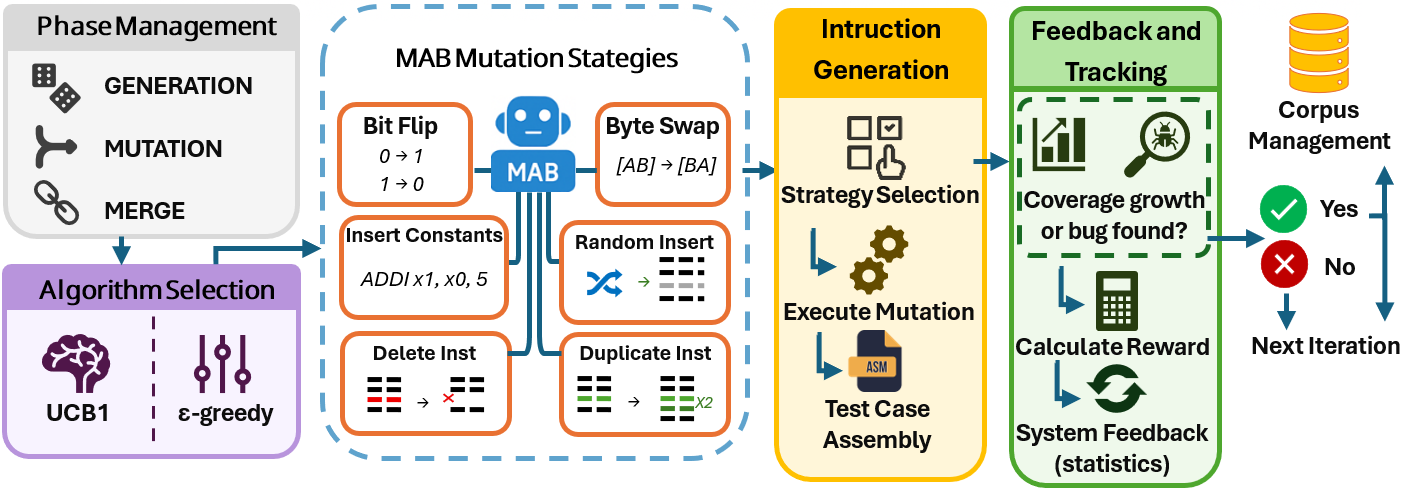}
    \caption{Multi-Armed Bandit Mutation.}
    \label{fig:mab_architecture}
\end{figure*}

In the previous phase, the six mutation strategies were introduced as possible actions that the MAB controller can select. 
Each mutated test case (stimulus) produces execution outcomes that must be translated into a numerical reward for the bandit algorithm. 
The reward function design defines how these outcomes are evaluated: it takes as input the coverage achieved, the presence or absence of bug-triggering mismatches, and the execution status, and produces as output a scalar reward value (the result of the reward calculation defined in Figure \ref{fig:mab_architecture}) for the selected strategy. 
This reward is then used to update the learning process of the MAB mutator.

\textbf{Coverage-Bug Weighted Reward Function}: 
In reinforcement learning, the reward function defines the feedback signal that drives strategy selection. 
A purely coverage-oriented reward tends to overemphasize marginal state exploration, while a purely bug-oriented reward may miss unexplored behaviors that could reveal latent faults. 
To address this trade-off, we design a reward formulation that jointly considers both aspects. 
The coverage–bug weighted reward balances exploration of new coverage with exploitation of bug-finding strategies using Equation~(\ref{eq:weighted_reward}):
\begin{equation}
R_1(s,t) = \alpha \cdot \Delta C(s,t) + \beta \cdot B(s,t)
\label{eq:weighted_reward}
\end{equation}
where $R_1(s,t)$ is the weighted reward for strategy $s$ at selection step $t$, $\Delta C(s,t)$ represents coverage increase, $B(s,t)$ indicates whether an ISA–RTL differential mismatch was observed (binary value), and $\alpha$ and $\beta$ are weighting parameters. 
In our implementation, $\alpha = 1$ and $\beta = 10$, assigning additional reward to differential mismatches while also rewarding coverage gains.

Once the reward values are computed for each strategy, the next step is to determine how the bandit controller selects among the available mutation strategies. 
This selection phase takes as input the reward estimates and historical performance of each strategy, and outputs the next strategy to be applied for test (stimulus) case generation (Instruction Generation in Figure \ref{fig:mab_architecture}). 
Our implementation supports two complementary algorithms (UCB1 and $\varepsilon$-greedy), illustrated in Figure~\ref{fig:mab_architecture}, which balance exploration and exploitation in different ways.

We selected UCB1 and $\varepsilon$-greedy algorithms based on their proven effectiveness in online learning scenarios with limited feedback, which directly matches our hardware fuzzing context. The choice is justified by three key factors:

\textbf{(i) Theoretical Foundations}: UCB1 uses confidence-adjusted reward estimates to balance exploration and exploitation, while $\varepsilon$-greedy provides a simple probabilistic exploration mechanism with low computational overhead.

\textbf{(ii) Hardware Fuzzing Compatibility}: Both algorithms can adapt mutation-strategy selection using scalar rewards derived from coverage gains and differential-mismatch outcomes, without requiring gradient-based optimization. They operate efficiently with the sparse reward structure typical in hardware verification where successful test cases are rare.

\textbf{(iii) Computational Efficiency}: Both algorithms require minimal computational overhead per decision, ensuring they do not impact fuzzing performance. UCB1's confidence-based selection and $\varepsilon$-greedy's probabilistic approach both scale well with increasing numbers of fuzzing iterations without memory growth.

In the following, these two algorithms are elaborated in more detail.

\textbf{UCB1 Algorithm}: This algorithm balances exploration and exploitation by assigning a score to each strategy that combines its observed average reward with an exploration bonus, as defined in Equation~(\ref{eq:ucb1}):
\begin{equation}
UCB1_j(t) = \bar{r}_j(t) + C \sqrt{\frac{2\ln t}{n_j(t)}}
\label{eq:ucb1}
\end{equation}
Here, $\bar{r}_j(t)$ is the average reward of strategy $j$ up to selection step $t$, $n_j(t)$ is the number of times strategy $j$ has been selected. 
The logarithmic term $\ln t$ ensures that as the number of selections increases, even strategies with fewer selections are periodically re-evaluated. This prevents the system from prematurely discarding potentially useful strategies. The parameter $C$ controls the degree of exploration: higher values encourage trying less-used strategies, while lower values make the algorithm focus more quickly on the best-performing ones. In this way, Equation~\ref{eq:ucb1} ensures that strategies with high observed rewards remain favored, but under-explored strategies also have a chance to be selected as the selection steps progress.

\textbf{$\varepsilon$-greedy Algorithm}: This algorithm implements a widely used exploration–exploitation strategy in reinforcement learning. 
With probability $\varepsilon$, a mutation strategy is selected uniformly at random to encourage exploration of alternative strategies, while with probability $1-\varepsilon$ the algorithm chooses the strategy with the highest average reward so far. 
This probabilistic mechanism provides a computationally efficient balance between trying new strategies and exploiting the currently best-performing one, as expressed in Equation~(\ref{eq:eps_greedy}):

\begin{equation}
\scalebox{0.9}{$
\text{Strategy Selection} = 
\begin{cases} 
\text{Random strategy} & \text{with probability } \varepsilon \\
\arg\max_j \bar{r}_j(t) & \text{with probability } 1-\varepsilon
\end{cases}
$}
\label{eq:eps_greedy}
\end{equation}

Equation~(\ref{eq:eps_greedy}) shows the selection rule of the $\varepsilon$-greedy algorithm. 
With probability $\varepsilon$, the system chooses a random strategy to ensure exploration. 
With probability $1-\varepsilon$, it selects the strategy with the highest observed average reward. 
This is expressed by the term $\arg\max_j \bar{r}_j(t)$, which means the index $j$ of the strategy that maximizes the average reward $\bar{r}_j(t)$ at step $t$.
In other words, among all available strategies, the algorithm deterministically picks the one that has performed best so far.

In practice, the ReFuzzRTL can be configured through the \texttt{MAB\_STRATEGY} parameter, which allows the user to choose whether to run the UCB1 or the $\varepsilon$-greedy algorithm. 
This implementation detail makes the framework flexible while keeping the mathematical foundations unchanged.



\subsubsection{Feedback Collection and Performance Tracking}

The Multi-Armed Bandit controller requires continuous performance monitoring to make informed strategy selections. This tracking phase serves two critical purposes: (1) collecting real-time performance data from each mutation strategy's execution, and (2) computing the mathematical parameters needed by the UCB1 and $\varepsilon$-greedy selection algorithms described in Equations~(\ref{eq:ucb1}) and~(\ref{eq:eps_greedy}).

The system maintains comprehensive statistics for each mutation strategy, categorized into two types:
(1) \textit{algorithmic parameters} that directly correspond to variables in Equations~(\ref{eq:ucb1}) and~(\ref{eq:eps_greedy}), and (2) \textit{implementation statistics} that support the overall feedback mechanism:

\begin{itemize}
\item \textbf{Selection Count} ($n_j$): \textit{[Algorithmic parameter]} Number of times each strategy has been chosen, directly used in UCB1 confidence bounds (Equation~(\ref{eq:ucb1})).
\item \textbf{Average Reward} ($\bar{r}_j$): \textit{[Algorithmic parameter]} Mean of the scalar rewards obtained by mutation strategy $j$, used by both UCB1 and $\varepsilon$-greedy algorithms (Equations~(\ref{eq:ucb1}) and~(\ref{eq:eps_greedy})).


\item \textbf{Reward Feedback}: \textit{[Implementation statistic]} After each execution, the selected mutation strategy receives a reward computed from its coverage gain and the presence or absence of an ISA–RTL differential mismatch, according to Equation~(\ref{eq:weighted_reward}).
\item \textbf{Strategy Performance Logging}: \textit{[Implementation statistic]} Real-time logging of strategy selections, success rates, and reward outcomes to CSV files for analysis and debugging.
\end{itemize}

The reward system in ReFuzzRTL adapts the traditional coverage-based feedback to the differential fuzzing context. A strategy receives positive reward when its generated test increases coverage or produces an ISA–RTL differential mismatch.

\subsection{Assertion Management}

\begin{figure}[h]
    \centering
    \includegraphics[width=1\linewidth]{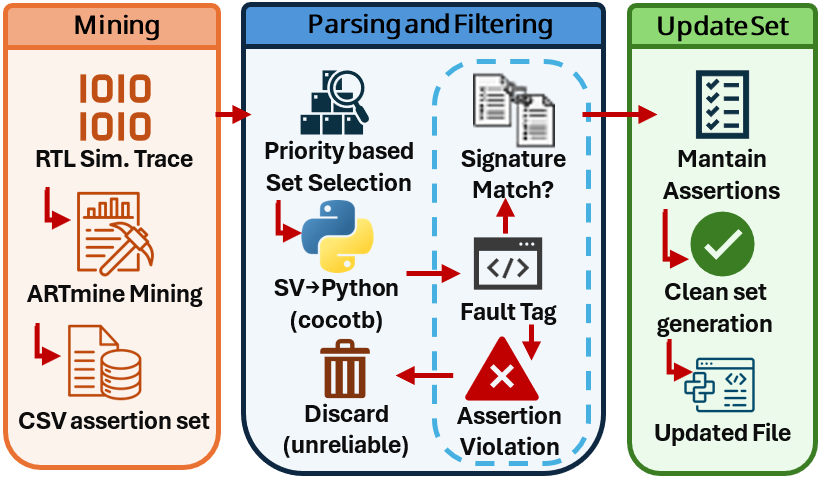}
    \caption{Assertion Management System}
    \label{fig:AssertionSys}
\end{figure}

The assertion management and validation system addresses a fundamental challenge in large-scale hardware verification: handling large scale hardware verification, ensuring that assertions can be effectively utilized while preserving verification quality and reliability. This system operates in three sequential phases to process mined assertion datasets, identify potentially unreliable properties, and prepare filtered assertion sets for subsequent runtime monitoring.
Figure~\ref{fig:AssertionSys} illustrates the main phases of the assertion management process, including assertion mining, parsing and filtering, and the generation of an updated set. This pipeline integrates with the fuzzing workflow, enabling real-time assertion validation during RTL simulation.

\textbf{Phase 1 - Assertion Mining}: The assertion management layer begins with assertion extraction using ARTmine~\cite{ARTmine}, an automated assertion miner that analyzes the simulation traces of RTL designs to generate SystemVerilog properties. ARTmine produces assertion set datasets by examining signal relationships, temporal behaviors, and design invariants across the target processor architectures. For our evaluation, this process generated 383,574 raw assertions across three RISC-V cores (Rocket: 162,601, Boom: 70,562, CVA6: 150,411).

\textbf{Phase 2 - Parsing and Filtering}: The mined assertions are parsed from SystemVerilog formatted assertions into a python cocotb assertion file, and then undergo quality evaluation through our fault tagging system using controlled experimental validation. 
This process operates with the same seed used during mining to perform validation fuzzing with assertion monitoring enabled, thereby providing a reproducible validation environment in which assertion violations can be correlated with ISA–RTL signature outcomes. 

During this validation phase, assertions are evaluated based on their correlation with differential testing outcomes, iteration by iteration (dashed subphase):
\begin{itemize}
    \item \textbf{Fault-tagged assertions}: Those that violate in iterations where ISA and RTL signatures match exactly (\texttt{signature\_match = True}). Since ISA–RTL signature agreement does not necessarily establish complete correctness, these violations are treated as potentially unreliable and may originate from mining noise, timing effects, or specification ambiguities.
    \item \textbf{Preserved assertions}: The only exception for preserving assertions that show violations in reliable campaigns is during iterations where we find differential signature mismatches (\texttt{signature\_match = False}). These assertions are preserved because their violations may correlate with erroneous processor behavior.
\end{itemize}

This phase can be found in Figure~\ref{fig:AssertionSys} in the layer \textit{Parsing and Filtering}. This seed-controlled methodology supports reproducible validation and helps relate assertion violations to differential-testing outcomes. 
  
\textbf{Phase 3 - Update Set}: Finally, the system automatically generates optimized assertion sets by excluding fault-tagged entries while preserving all potentially valid assertions. This process produces filtered assertion sets that retain potentially valid properties for subsequent fuzzing campaigns. The system maintains an automated dynamic deployment based on the best available assertion set defined by priority and DUT, as shown in Figure~\ref{fig:AssertionSys}.


This procedure fault-tagged and filtered 81,640 of the 383,574 mined assertions (21.3\%) as potentially unreliable, retaining 301,934 assertions for subsequent fuzzing campaigns. 

\subsection{Simulation \& Execution}

As illustrated in Figure \ref{fig:framework_overview}, one other layer of our framework is Simulation and Execution. This layer implements parallel differential testing by running each generated test case on two distinct models: the ISA simulation and RTL simulation. The ISA simulation component uses the Spike RISC-V ISA simulator as the reference model, executing test binaries and generating register signatures for comparison against the RTL implementation. The RTL simulation component employs cocotb-based Python testbenches to drive the corresponding RTL designs (Rocket, Boom, CVA6), executing the same test cases while simultaneously monitoring assertion violations in real-time through the assertion management system. Both simulators generate comparable register signatures and execution traces, with the RTL simulation additionally capturing detailed signal-level behavior and assertion validation results that feed into the subsequent comparison phase.

\subsection{Comparison \& Analysis}

As depicted in Figure \ref{fig:framework_overview}, the comparison and analysis component performs multi-step validation by analyzing the outputs from both simulation layers to detect bugs and guide the fuzzing process. The differential signature checker compares ISA and RTL register signatures to identify mismatches that indicate potential functional bugs, automatically categorizing results into successful executions, differential mismatches, timeouts, or illegal memory accesses. Simultaneously, the assertion validator analyzes RTL assertion violations in the context of signature comparison results: assertions that violate during signature-matched iterations are fault-tagged as potentially unreliable, while those that violate during iterations with differential mismatches are preserved as potential indicators of erroneous processor behavior. Coverage growth and ISA–RTL differential-mismatch outcomes are returned to the MAB reward calculation system to guide subsequent mutation-strategy selection. In parallel, assertion violations are recorded to provide complementary property-level validation.

\section{Experimental Results}
\label{sec:experiment}
In this section, we present the experimental results and a detailed analysis of ReFuzzRTL.

\subsection{Multi-Armed Bandit Parameter Optimization}
\label{subsec:mab_optimization}

To validate the effectiveness of our MAB mutation selection strategy and determine optimal parameters, we conducted a comprehensive parameter exploration across 12 distinct configurations and compared the results with Difuzz-RTL\cite{9519470}. The evaluation was performed on the Boom\cite{riscvboom}, Rocket\cite{rocketchip}, and CVA6\cite{cva6} cores, highlighting the robustness of the approach across different RISC-V architectures. 

\subsubsection{Experimental Methodology}

Our parameter optimization campaign evaluated two primary MAB algorithms across varying parameter configurations:

\textbf{UCB1 Variants}: We applied Upper Confidence Bound with different exploration coefficients (conservative, moderate, aggressive, very aggressive) for the experiments using UCB1 algorithm.

\textbf{$\varepsilon$-greedy Variants}: We used $\varepsilon$-greedy selection with different exploration/exploitation balances (minimal, low, moderate, balanced, exploratory, aggressive), enabling the analysis of different exploration intensities.

\textbf{Hybrid Approach}: We combined UCB1 and epsilon strategies to balance exploration and exploitation in our experiments.

Each configuration was evaluated on each DUT across 20 different random seeds, with 1500 fuzzing iterations per run, corresponding to 30,000 fuzzing iterations per configuration per DUT. The evaluation focused on coverage achievement, mismatch detection rates, and computational efficiency metrics.

It is noteworthy that in our following experimental results, the notation \texttt{V\textit{N}} (e.g., \texttt{v1\_ucb1\_default}) denotes the internal index of the configuration in our evaluation campaign, where \texttt{V} means \emph{Version} and \texttt{N} corresponds to its identifier among the 12 tested variants.

Table~\ref{tab:mab_parameter_configurations} presents the parameter values of the seven configurations retained for detailed analysis from the broader evaluation of twelve MAB configurations. These selections cover a graded exploration–exploitation sweep, from conservative strategies that prioritize proven mutations to exploratory and aggressive settings that emphasize discovering new patterns. It should be noted that while we explored a broader set of configurations with different parameterizations of UCB1 and $\varepsilon$-greedy (12 in total), the information in this table and the results presented in the paper correspond to the best and most insightful variants to keep the presentation concise (Hybrid results are omitted as they were not among the top performers in our selection).

The parameter selection strategy balances theoretical foundations \cite{sutton2018reinforcement} with practical considerations.  
For UCB1, we use $C=1.41$ (approximately $\sqrt{2}$), as the exploration coefficient.  
For $\varepsilon$-greedy we show six exploration intensities: minimal ($\varepsilon=0.01$), low ($\varepsilon=0.05$), \emph{moderate} ($\varepsilon=0.10$), \emph{balanced} ($\varepsilon=0.15$), \emph{exploratory} ($\varepsilon=0.25$), and \emph{aggressive} ($\varepsilon=0.40$).
This graded coverage of the exploration spectrum ensures that our evaluation captures how each DUT benefits from different exploration pressures.

\begin{table}[ht]
\centering
\scriptsize
\caption{MAB algorithm parameter configurations}
\label{tab:mab_parameter_configurations}
\renewcommand{\arraystretch}{1.2}
\setlength{\tabcolsep}{5pt}
\begin{tabular}{@{}lccc@{}}
\toprule
\textbf{Configuration} & \textbf{Parameter} & \textbf{Value} & \textbf{Interpretation} \\
\midrule
DifuzzRTL\cite{9519470} & - & - & Basic mutation strategy (no MAB) \\
\midrule
V1: UCB1 Default & $C$ & 1.41 & Balanced confidence exploration \\
V6: Epsilon Minimal & $\varepsilon$ & 0.01 & Minimal exploration (1\%) \\
V7: Epsilon Low & $\varepsilon$ & 0.05 & Mostly exploit, little explore \\
V8: Epsilon Moderate & $\varepsilon$ & 0.10 & 10\% Exploration \\
V9: Epsilon Balanced & $\varepsilon$ & 0.15 & 15\% Exploration \\
V10: Epsilon Exploratory & $\varepsilon$ & 0.25 & Higher exploration rate \\
V11: Epsilon Aggressive & $\varepsilon$ & 0.40 & Strong exploration (diversity) \\
\bottomrule
\end{tabular}
\end{table}

\subsubsection{Performance Analysis Results}

Table~\ref{tab:mab_top_coverage} presents the comparative performance of the top-performing MAB configurations from our broader evaluation campaign across the three RTL designs. 
In this table, "DUT" identifies the tested architecture, the "Configuration" column denotes the tested MAB parameter setting, while "Avg. Coverage" reports the average number of coverage points reached.
The "$\pm$ std" values in the results indicate the standard deviation across runs, reflecting the variability of results.
The column "Efficiency" measures coverage points achieved per second of execution time, and column "Impr." indicates the relative coverage-efficiency improvement over DiFuzz-RTL ($((\text{ReFuzzRTL} - \text{DiFuzz-RTL}) / \text{DiFuzz-RTL}) \times 100$).
These consolidated results highlight the consistent gains of ReFuzzRTL under diverse configurations and DUTs.

The coverage optimization results in Table~\ref{tab:mab_top_coverage} confirm the effectiveness of MAB-driven strategies across all evaluated architectures. While the relative gains over DiFuzzRTL range from +5.60\% in CVA6 to +8.64\% in Rocket, the improvements remain consistent across cores. Notably, the out-of-order Boom design benefits from low exploration (V7: Epsilon Low, +5.77\%), whereas the in-order Rocket core achieves its best efficiency with balanced exploration (V1: UCB1 Default, +8.64\%). Similarly, CVA6 exhibits a steady improvement of +5.60\% under UCB1 Default. Additionally, the "Avg. of Versions" in Table~\ref{tab:mab_top_coverage} shows that, on average, and considering all selected versions, ReFuzzRTL outperforms DiFuzz-RTL across all three benchmarks. These results indicate that the optimal mutation policy can be architecture-dependent, with different exploration–exploitation balances favoring different pipeline types. These results indicate that adaptive mutation selection can improve coverage-acquisition efficiency, although the improvements vary across configurations and target architectures.

\begin{table}[ht]
\centering
\scriptsize
\caption{Coverage optimization results across different RTL designs.}
\label{tab:mab_top_coverage}
\renewcommand{\arraystretch}{1.2}
\setlength{\tabcolsep}{5pt}
\begin{tabular}{@{}l l c c c@{}}
\toprule
\textbf{DUT} & \textbf{Configuration} & \textbf{Avg. Coverage} & \textbf{Efficiency} & \textbf{Impr.} \\
 & (V\#) & ($\pm$ std) & (cov/sec) & vs. DiFuzz-RTL \\
\midrule

\multirow{5}{*}{Boom}
  & DiFuzz-RTL              & 185,728 $\pm$ 16,190   & 75.62 & -- \\
  & V1       & 197,818 $\pm$ 15,759 & 79.91 & \multirow{4}{*}{\makecell[c]{\textbf{+5.77\%}\\\textbf{(V7)}}} \\
  & \textbf{V7}        & 185,094 $\pm$ 13,724   & \textbf{79.98} & \\
  & V8   & 185,234 $\pm$ 16,527   & 78.91 & \\
  & V11 & 190,108 $\pm$ 15,168  & 77.81 & \\
& Avg. of Versions
& \textit{189,564 $\pm$ 15,295} & \textit{79.15} & \textit{+4.67\%} \\

\midrule

\multirow{5}{*}{Rocket}
  & DiFuzz-RTL               & 35,369 $\pm$ 1,584 & 20.61 & -- \\
  & \textbf{V1}        & 36,096 $\pm$ 1,236 & \textbf{22.39} & \multirow{4}{*}{\makecell[c]{\textbf{+8.64\%}\\\textbf{(V1)}}} \\
  & V6 & 34,770 $\pm$ 1,622 & 22.00 & \\
  & V8    & 35,759 $\pm$ 1,451 & 21.18 & \\
  & V11 & 36,525 $\pm$ 1,718 & 21.95 & \\
& Avg. of Versions
& \textit{35,788 $\pm$ 1,507} & \textit{21.88} & \textit{+6.16\%} \\
\midrule

\multirow{5}{*}{CVA6}
  & DiFuzz-RTL               & 35,728 $\pm$ 1,755 & 21.42 & -- \\
  & \textbf{V1} & 37,197 $\pm$ 1,713 & \textbf{22.62} & \multirow{4}{*}{\makecell[c]{\textbf{+5.60\%}\\\textbf{(V1)}}} \\
  & V8     & 35,442 $\pm$ 1,793 & 21.10 & \\
  & V9     & 35,738 $\pm$ 1,645 & 22.16 & \\
  & V10 & 36,148 $\pm$ 2,361 & 20.24 & \\
& Avg. of Versions
& \textit{36,131 $\pm$ 1,878} & \textit{21.53} & \textit{+0.51\%} \\

\bottomrule
\end{tabular}

\vspace{2mm}
\footnotesize
\begin{tabular}{@{}p{0.19\linewidth}p{0.72\linewidth}@{}}
\textbf{Efficiency:} & Coverage points achieved per second of execution time. \\
\textbf{Impr.:} & Relative coverage-efficiency improvement over DiFuzz-RTL (best reported configuration per DUT).
\end{tabular}
\end{table}

More importantly, in fuzzers, mismatch detection represents a high impact on the bug-finding effectiveness of a fuzzer. 
Table~\ref{tab:mab_mismatches} reports the mismatch-related results for the top-performing configurations across the same three RTL designs. 
Here, "Avg. Mismatch" indicates the mean number of ISA–RTL mismatches detected, with "$\pm$ std" showing the standard deviation across runs. 
The "Efficiency" column captures mismatches discovered per 1000 seconds of execution. 
Finally, "Impr." denotes the best relative improvement in mismatch efficiency compared to DiFuzz-RTL.

\begin{table}[ht]
\centering
\scriptsize
\caption{Mismatch-detection results across different RTL designs.}
\label{tab:mab_mismatches}
\renewcommand{\arraystretch}{1.2}
\setlength{\tabcolsep}{3pt}
\begin{tabular}{@{}l l c c c c@{}}
\toprule
\textbf{DUT} & \textbf{Config.} & \textbf{Avg. Mismatch} & \textbf{Efficiency} & \textbf{Impr.} \\
 & (V\#) & ($\pm$ std) & (mis./1000s) & vs Difuzz-RTL \\
\midrule

\multirow{5}{*}{Boom}
  & Difuzz-RTL & 689.10 $\pm$ 29.14 & 413.673 & -- \\
  & V1  & 763.70 $\pm$ 41.55 & 454.067 & \multirow{4}{*}{\makecell[c]{\textbf{+16.50\%}\\\textbf{(V8)}}} \\
  & V7  & 753.50 $\pm$ 35.95 & 481.827 & \\
  & \textbf{V8}  & 766.75 $\pm$ 52.49 & \textbf{481.948} & \\
  & V11 & 781.10 $\pm$ 49.09 & 470.786 & \\
  & Avg. of Versions
  & \textit{766.26 $\pm$ 44.77} & \textit{472.157} & \textit{+14.14\%} \\

\midrule

\multirow{5}{*}{Rocket}
  & Difuzz-RTL & 1.75 $\pm$ 1.76 & 1.50 & -- \\
  & V1  & 1.75 $\pm$ 1.58 & 1.60 & \multirow{4}{*}{\makecell[c]{\textbf{+52.67\%}\\\textbf{(V6)}}} \\
  & \textbf{V6}  & 2.45 $\pm$ 2.84 & \textbf{2.29} & \\
  & V8  & 2.25 $\pm$ 1.84 & 1.98 & \\
  & V11 & 1.40 $\pm$ 1.20 & 1.23 & \\
  & Avg. of Versions
  & \textit{1.96 $\pm$ 1.87} & \textit{1.775} & \textit{+18.33\%} \\

\midrule

\multirow{5}{*}{CVA6}
& Difuzz-RTL & 2.15 $\pm$ 1.59 & 1.92 & -- \\
  & \textbf{V1} & 3.65 $\pm$ 2.82 & \textbf{3.28} & \multirow{4}{*}{\makecell[c]{\textbf{+70.83\%}\\\textbf{(V1)}}} \\
  & V8  & 2.90 $\pm$ 3.52 & 2.55 & \\
  & V9  & 1.70 $\pm$ 1.52 & 1.56 & \\
  & V10  & 2.80 $\pm$ 3.72 & 2.32 & \\
  & Avg. of Versions
  & \textit{2.76 $\pm$ 2.90} & \textit{2.428} & \textit{+26.43\%} \\

\bottomrule
\end{tabular}

\vspace{2mm}
\footnotesize
\begin{tabular}{@{}p{0.27\linewidth}p{0.69\linewidth}@{}}
\textbf{Efficiency:} & Average mismatches per 1000 seconds of execution. \\
\textbf{Impr.:} & Mismatch-detection efficiency improvement vs. DiFuzz-RTL (best config per DUT).
\end{tabular}
\end{table}

In the "Avg. of Versions" rows of Tables~\ref{tab:mab_top_coverage} and~\ref{tab:mab_mismatches}, the reported values are arithmetic averages across the four configurations shown for each DUT, including the corresponding standard deviations.
The mismatch-oriented results in Table~\ref{tab:mab_mismatches} demonstrate that ReFuzzRTL achieves significant improvements in bug detection efficiency compared to DiFuzz-RTL across all tested architectures. In the Boom design, the Epsilon Moderate (V8) reached a +16.5\% improvement in mismatch efficiency. The in-order Rocket core showed a relative enhancement with the Epsilon Minimal variant (V6), achieving a remarkable +52.67\% increase in mismatch efficiency. On the other hand, the CVA6 core exhibited a +70.83\% improvement under the UCB1 Default configuration (V1), showing that balanced exploration strategies effectively uncover diverse inconsistencies across different architectural designs. Furthermore, according to the "Avg. of Versions," ReFuzzRTL achieves higher performance than DiFuzz-RTL across all three benchmarks when considering the average over all selected versions.

Overall, our experimental results in Tables~\ref{tab:mab_top_coverage} and~\ref{tab:mab_mismatches} reveal that while coverage gains remained moderate (approximately +5.60–8.64\%), the improvements in mismatch detection were far more pronounced, reaching up to +70.83\% for CVA6. This divergence underscores the strength of adaptive mutation prioritization: rather than merely maximizing state-space exploration, MAB-driven fuzzing learns to focus on execution paths that are more likely to trigger ISA–RTL discrepancies. These results suggest that adaptive mutation selection can increase the rate of differential-mismatch discovery even when the corresponding gains in coverage efficiency are comparatively modest.

\subsection{ReFuzzRTL vs DiFuzz-RTL Comparative Analysis}
\label{subsec:assertrlfuzz_comparison}

This subsection presents a direct performance comparison between ReFuzzRTL and the DiFuzz-RTL\cite{9519470} implementation. The comparison demonstrates the substantial improvements achieved through our intelligent mutation selection strategies.

\subsubsection{Framework Overview}

\textbf{DiFuzz-RTL}: This framework employs basic mutation selection, representing an important reference in RTL register differential testing. This approach lacks intelligent mutation prioritization and sophisticated assertion validation mechanisms.

\textbf{ReFuzzRTL}: Our framework integrates three key innovations over Difuzz-RTL: (1) Multi-Armed Bandit intelligent mutation selection, (2) Comprehensive assertion mining, cleaning and validation, and (3) Adaptive test generation with real-time performance feedback.

\subsubsection{Performance Metrics Comparison}

Table~\ref{tab:framework_comparison} summarizes the DiFuzz-RTL baseline and representative ReFuzzRTL configurations for each DUT, illustrating the trade-offs between coverage and mismatch-detection efficiency. The representative configurations are V7 for Boom, V6 for Rocket, and V1 for CVA6, illustrating different coverage and mismatch-efficiency trade-offs.

In this table, the "Coverage" metric reports the mean number of coverage points reached, while "Cov. Eff." (Coverage Efficiency) denotes the number of register coverage points achieved per second of execution time.  
The "Mismatches" column captures the average number of differential mismatches identified, and "Mis. Eff." (Mismatch Efficiency) quantifies the mismatch-detection rate per 1000 seconds of execution.  
The "Improvement" column summarizes the relative efficiency improvements of the representative ReFuzzRTL configurations shown in Table~\ref{tab:framework_comparison} over the DiFuzz-RTL baseline.

\begin{table}[ht]
\centering
\scriptsize
\caption{ReFuzzRTL vs DiFuzz-RTL performance comparison}
\label{tab:framework_comparison}
\renewcommand{\arraystretch}{1.2}
\setlength{\tabcolsep}{4pt}
\begin{tabular}{@{}l c c c c c@{}}
\toprule
\textbf{DUT} & \textbf{Coverage} & \textbf{Cov. Eff.} & \textbf{Mismatches} & \textbf{Mis. Eff.} & \textbf{Improvement} \\
& (Avg.) & (cov/sec) & (Avg.) & (/1000s) & [Cov]; [Mismatch] \\
\midrule
\multicolumn{6}{@{}l}{\emph{DiFuzz-RTL}} \\
Boom   & 185,728  & 75.62 & 689.10 & 413.67 & -- \\
Rocket & 35,369   & 20.61 & 1.75  & 1.50 & -- \\
CVA6   & 35,728   & 21.42 & 2.15  & 1.92 & -- \\
\midrule
\multicolumn{6}{@{}l}{\emph{ReFuzzRTL (representative configuration per DUT)}} \\
Boom (V7)   & 185,094 & 79.98 & 753.50 & 481.83  & \textbf{[+5.77\%; +16.48\%]} \\
Rocket (V6) & 34,770  & 22.00 & 2.45  & 2.29 & \textbf{[+6.75\%; +52.67\%]} \\
CVA6 (V1)   & 37,197  & 22.62 & 3.65  & 3.28 & \textbf{[+5.60\%; +70.83\%]} \\
\bottomrule
\end{tabular}

\vspace{2mm}
\footnotesize
\begin{tabular}{@{}p{0.28\linewidth}p{0.68\linewidth}@{}}
\textbf{Cov. Eff.:} & Coverage points per second. \\
\textbf{Mis. Eff.:} & Mismatches per 1000 seconds. \\
\end{tabular}
\end{table}

The results presented in Table~\ref{tab:framework_comparison} demonstrate consistent improvements across all evaluated designs when adopting ReFuzzRTL over DiFuzz-RTL.
For the Boom architecture, ReFuzzRTL (V7: Epsilon Low) achieves a +5.77\% increase in coverage efficiency and a +16.48\% improvement in mismatch efficiency.
For Rocket, the Epsilon Minimal configuration (V6) yields the most notable performance gains, with +6.75\% higher coverage efficiency and +52.67\% improvement in mismatch efficiency.
Similarly, in CVA6, the UCB1 Default configuration (V1) achieves +5.60\% higher coverage efficiency and a remarkable +70.83\% improvement in mismatch efficiency, demonstrating its effectiveness for the evaluated CVA6 design.
Overall, these findings confirm that integrating MAB-guided mutation selection not only improves coverage efficiency across designs but, more critically, improves differential-mismatch detection efficiency, substantially accelerating the RTL verification process.

\subsection{Assertion-Based and Hardware Trojan Detection Analysis of ReFuzzRTL}
\label{subsec:mutation_experiments}

To evaluate the effectiveness of ReFuzzRTL more comprehensively, we extended our experiments to the context of assertion-based verification and hardware Trojan detection. We adopted the ARTmine assertion miner \cite{ARTmine}, integrated it into the ReFuzzRTL framework, and mined assertions for our evaluations. In this regard, we conducted controlled mutation-injection experiments on the previously mentioned three RISC-V cores: Boom, Rocket, and CVA6.

\subsubsection{Mutation Strategy}
\label{subsubsec:mutation_setup}


We developed a Python mutation injection framework that automatically generates and injects mutants into RTL designs, following the details in~\cite{6233020}. We used a complete set of mutants that converted all operators and bits, injecting 5 of them into the design per injection campaign. Table~\ref{tab:mutation_types} provides details on the injected mutants, including the types of mutated operators in the column ’Mutation Category’ and the changes made to the operators listed in each row of the ’Operators Applied’ column.
\vspace{-2mm}
\begin{table}[ht]
\centering
\scriptsize
\caption{Mutation operator types applied in our experiments}
\label{tab:mutation_types}
\renewcommand{\arraystretch}{1.2}
\setlength{\tabcolsep}{5pt}
\begin{tabular}{@{}ll@{}}
\toprule
\textbf{Mutation Category} & \textbf{Operators Applied} \\
\midrule
Arithmetic Operators & +, -, ×, /, \% \\
Relational Operators & ==, !=, >, <, >=, <= \\
Logical Operators & \&\&, || \\
Assignment Operators & +=, -=, ×=, /=, \%=, = \\
Unary Operators & +, -, \~{}, ! \\
Bitwise Operators & \texttt{<<}, \texttt{>>}, \texttt{\&}, \texttt{|}, \texttt{\^{}} \\
Bitwise Assignment Operators & \texttt{<<=}, \texttt{>>=}, \texttt{\&=}, \texttt{|=}, \texttt{\^{}=} \\
\bottomrule
\end{tabular}
\end{table}

\subsubsection{Mutation Detection Results}
\label{subsubsec:mutation_results}

Table~\ref{tab:mutation_summary} presents a comprehensive summary of our mutation campaign across the three RISC-V cores. For each core, we conducted 100 RTL mutation campaigns with five injected mutants per campaign and 1000 fuzzing iterations per run, corresponding to 100,000 iterations per core and 300,000 iterations across the three DUTs.

\begin{table}[]
\centering
\scriptsize
\caption{Assertion-guided mutation results for RISC-V cores}
\label{tab:mutation_summary}
\renewcommand{\arraystretch}{1.1}
\setlength{\tabcolsep}{3pt}
\begin{tabular}{@{}lcccccc@{}}
\toprule
\textbf{Core} & \textbf{Runs} & \textbf{M/F} & \textbf{MV} & \textbf{Iter.} & \textbf{Succ.} & \textbf{Time (s)} \\
\midrule
Boom   & 100 & 5 & 55 & 1000 & 991.3 & 2208.0 \\
Rocket & 100 & 5 & 53 & 1000 & 992.6 & 1210.8 \\
CVA6   & 100 & 5 & 32 & 1000 & 993.2 & 1351.7 \\
\bottomrule
\end{tabular}
\vspace{2mm}

\footnotesize
\begin{tabular}{@{}p{0.16\linewidth}p{0.74\linewidth}@{}}
\textbf{Runs:} & Number of mutated RTL files successfully executed \\
\textbf{M/F:} & Mutants per mutated RTL file (five per campaign) \\
\textbf{MV:} & Runs exhibiting at least one assertion violation \\
\textbf{Iter.:} & Fuzzing iterations per experimental run \\
\textbf{Succ.:} & Average successful iterations before termination \\
\textbf{Time:} & Average execution time per run
\end{tabular}
\end{table}

The results demonstrate the effectiveness of our approach. Notably, assertion violations were observed in 55 of 100 Boom campaigns, 53 of 100 Rocket campaigns, and 32 of 100 CVA6 campaigns. The consistently high success iteration rates (>991 out of 1000) across all cores indicate stable behavior during the fuzzing campaigns.

\subsubsection{Hardware Trojan Detection Evaluation}
\label{subsec:trojan_detection}

To further validate our framework's capability in detecting security threats, we conducted controlled Hardware Trojan injection experiments across multiple architectural levels. This comprehensive evaluation demonstrates the framework's effectiveness in identifying malicious modifications that could compromise processor integrity.

\subsubsection{Threat Model for RTL Trojan Insertion}

In line with prior studies on RTL-level Trojan insertion~\cite{HW_Trojan_ML}, we consider adversaries operating during the design phase of the hardware development cycle. Specifically, the focus is on open RISC-V implementations where the RTL code is accessible and can be deliberately modified by malicious actors. These modifications take the form of Hardware Trojans embedded into critical processor modules, with the intent of compromising system integrity, degrading reliability, or inflicting financial damage on the design owner.  

\textbf{Adversary’s Goal:} The attacker seeks to alter processor functionality by introducing Trojans that may cause incorrect computations, unauthorized state transitions, or subtle corruption of program execution.  

\textbf{Adversary’s Knowledge:} The adversary is assumed to have detailed knowledge of the RTL modules and their functions, enabling precise insertion of Hardware Trojans into vulnerable components.  

\textbf{Adversary’s Capability:} Trojans are designed using classical trigger–payload architectures, where triggers rely on rare events or multi-condition sequences, and payloads modify data paths, disrupt control flow, or manipulate privileged state. These design choices ensure that Trojans remain dormant under typical workloads but can be activated by carefully crafted rare instruction patterns.  

\textbf{Adversary’s Limitation:} The attacker cannot manipulate analog components, the fabrication process, or the synthesis tools; the threat is strictly limited to digital RTL-level modifications.  

\subsubsection{Hardware Trojan Analysis}

Our Hardware Trojan evaluation focused on internal processor modules—specifically targeting the ALU datapath in Rocket, the Decode Unit in Boom, and the CSR File in CVA6.
These modules represent critical components of the processor pipeline and state management, frequently highlighted in RISC-V designs as essential for instruction execution, decoding, and control/status handling~\cite{electronics13010120, HeidariIman2025chaptsec}.

We implemented three distinct Hardware Trojan variants following established Trojan taxonomies from the literature~\cite{8956251,Tehranipoor2010ASO, Iman_2024}. 
Our internal module Trojans were embedded into specific functional units of the processor pipeline, affecting instruction execution and data processing capabilities. This attack vector reflects a common adversarial approach where critical computational components are targeted to maximize the impact of a successful activation. The implemented Hardware Trojans are classified as follows:

\textbf{Trojan Type 0}: \textit{Rare event trigger} - Activates on specific instruction-operand combinations targeting arithmetic operations.

\textbf{Trojan Type 1}: \textit{Multi-condition trigger} - Requires multiple instruction types with logical operations and specific data patterns.

\textbf{Trojan Type 2}: \textit{Conditional Trigger} - Triggers on comparison operations when encountering predetermined bit patterns.

Each Hardware Trojan follows the classical trigger-payload model~\cite{HW_Trojan_ML, 11257462} where activation requires specific combinations of instruction opcodes and operand patterns, as illustrated in Listing~\ref{lst:trojan_triggers}.

\begin{lstlisting}[style=verilog-style, caption=Hardware Trojan trigger structure, label=lst:trojan_triggers]
// Trojan Trigger Architecture
assign trojan_trigger = (instruction_type == TARGET_OP) && (operand_data[N:M] == TRIGGER_PATTERN);

// Conditional payload activation
assign modified_output = trojan_trigger ? payload_function(input) : normal_function(input);
\end{lstlisting}

\subsubsection{Hardware Trojan Detection Results}

Table~\ref{tab:trojan_detection} summarizes the Trojan detection capabilities of ReFuzzRTL across different RISC-V architectures and Trojan variants. 
In this table, the "DUT" column lists the Devices Under Test (Boom, Rocket, and CVA6). 
The column "Trojan" specifies the injected Trojan type, corresponding to the three variants mentioned earlier. 
The column "\#Assertions Viol." reports the number of assertion violations triggered by the inserted Trojan, representing the contribution of the assertion-based verification system. 
The column "ISA–RTL Mismatch" indicates whether ISA–RTL differential checking detected at least one mismatch during the fuzzing campaign, independently of the assertion-violation results. 
Finally, the column "Trojan Detection" summarizes the overall detection outcome, which is positive if either assertions, mismatches, or both revealed anomalous behavior. 

\begin{table}[ht]
\centering
\scriptsize
\caption{Hardware Trojan detection results across RISC-V architectures}
\label{tab:trojan_detection}
\renewcommand{\arraystretch}{1.2}
\setlength{\tabcolsep}{4pt}
\begin{tabular}{@{}lcccc@{}}
\toprule
\textbf{DUT} & \textbf{Trojan} & \textbf{\#Assertions Viol.} & \textbf{ISA–RTL Mismatch} & \textbf{Trojan Detection} \\
\midrule
\multirow{3}{*}{Boom} 
  & Trojan~0      &  312   & Yes & $\checkmark$ \\
  & Trojan~1   &  32   & Yes & $\checkmark$ \\
  & Trojan~2      &  32   & Yes & $\checkmark$ \\
\midrule
\multirow{3}{*}{Rocket} 
  & Trojan~0      &   524   & Yes & $\checkmark$ \\
  & Trojan~1   &  159   & Yes & $\checkmark$ \\
  & Trojan~2      &  48   & Yes & $\checkmark$ \\
\midrule
\multirow{3}{*}{CVA6} 
  & Trojan~0      &   914   & Yes & $\checkmark$ \\
  & Trojan~1  &   210  & Yes & $\checkmark$ \\
  & Trojan~2   &  67  & Yes & $\checkmark$ \\
\bottomrule
\end{tabular}

\begin{center}
\footnotesize
$\checkmark$: Trojan detected during fuzzing.
\end{center}
\end{table}
Our results show that ReFuzzRTL successfully detected all injected Hardware Trojans across the three tested cores. Assertion-violation counts varied across the evaluated cores and Trojan scenarios, providing additional property-level information about the observed behavior during the injection experiments. 
In all nine cases, both assertion violations and ISA–RTL differential mismatches were observed, demonstrating that assertion monitoring provides complementary property-level information alongside differential checking.

\section{Discussion} \label{sec:discussion}

This section discusses the broader implications of our work, limitations of the current approach, and considerations for practical deployment in industrial verification environments.

\subsection{Methodological Insights and Implications}

\textbf{Reinforcement Learning in Hardware Verification}: Our experimental validation demonstrates that Multi-Armed Bandit approaches can effectively adapt to the dynamic nature of RTL verification tasks. The observed improvements across Boom, Rocket, and CVA6 demonstrate the potential of adaptive MAB-based mutation selection, while differences among the best-performing configurations indicate that its effectiveness depends on the target architecture.
Unlike traditional software fuzzing where execution paths may be more predictable, hardware verification presents complex state spaces where intelligent exploration strategies yield significant benefits.

\textbf{Assertion Quality and Ground Truth Validation}: The assertion-validation procedure filters 21.3\% of the mined assertions as potentially unreliable, addressing the challenge of preparing assertion sets for subsequent runtime verification. The proposed validation procedure uses ISA–RTL signature agreement to identify and filter potentially unreliable assertions, while preserving properties whose violations may correlate with differential mismatches.


\subsection{Hardware Security Implications}

\textbf{Trojan Detection Capabilities}: Our evaluation reveals distinct detection patterns across processor architectures, providing insights into architectural vulnerability characteristics. All nine injected Trojans were detected during the evaluated fuzzing campaigns, demonstrating the framework's effectiveness for the considered trigger–payload scenarios. The observed differences across processor designs motivate further investigation of architecture-dependent Trojan activation and detection behavior. 

\textbf{Verification and Security Validation}: The framework's dual capability for functional verification and security validation demonstrates the potential for unified approaches that address both verification and security concerns. This integration offers a complementary approach to functional verification and hardware security evaluation.

\subsection{Limitations}

\textbf{Architectural Scope}: While our evaluation covers three major RISC-V architectures, the generalizability to other instruction set architectures remains to be validated. The RISC-V focus, while comprehensive within its domain, may limit the immediate applicability of findings to other architectural families with different design principles and verification challenges. Nevertheless, the MAB-based mutation selection and assertion validation mechanisms could be adapted to other processor architectures by integrating suitable instruction generators and reference models.




\subsection{Ready to use Research Platform and Accessibility}

Beyond its primary verification capabilities presented in the previous sections, ReFuzzRTL introduces robust research platform features that distinguish it from existing open-source RTL fuzzing frameworks. 
The framework's design prioritizes research community accessibility and extensibility:

\textbf{Minimal Deployment Overhead}: The platform integrates with established RTL simulation and verification components, supporting adoption in research environments equipped with the required simulation tools and reference models.

\textbf{Configurable Complexity}: Users can selectively enable advanced features based on their research objectives, from basic to comprehensive ML-guided verification campaigns, ensuring scalability across different research contexts.

\textbf{Usability}: ReFuzzRTL emphasizes accessibility not only at the infrastructure level but also at the user experience level. The framework produces detailed, well-structured reports and logs that facilitate interpretability of results, and optional simulation data collection useful for ML applications. Comprehensive documentation ensures that each component and workflow can be readily understood. This focus on usability addresses a common limitation of existing open-source fuzzing frameworks, which often lack transparency, adequate reporting, or accessible documentation.

\subsection{Future Work and Research Opportunities}

\textbf{Real-Time Adaptive Verification}: Future work could explore dynamic adaptation of verification strategies based on real-time analysis of design behavior, enabling verification campaigns that automatically adjust focus areas based on observed design characteristics, assertions, and bug patterns.





\section{Conclusion}
\label{sec:conclusion}


In this paper, we introduced ReFuzzRTL, a reinforcement learning–based RTL fuzzing framework that enhances hardware verification through adaptive mutation selection strategies and intelligent assertion management. By combining assertion mining and fault-tagging with Multi-Armed Bandit-based mutation selection, ReFuzzRTL improves coverage efficiency and differential-mismatch detection efficiency over DiFuzz-RTL across the evaluated RISC-V processors. Beyond its verification capabilities, it offers an extensible and reproducible research platform with automated reporting and standardized data export, supporting future ML-assisted verification studies. We believe ReFuzzRTL serves not only as a practical verification tool but also as a long-term community resource for advancing intelligent hardware verification.

\bibliographystyle{IEEEtran}
\begingroup
\raggedleft
\bibliography{references/references}

@IEEEtranBSTCTL{IEEEexample:BSTcontrol,
  CTLuse_forced_etal       = "yes",
  CTLmax_names_forced_etal = "2",
  CTLnames_show_etal       = "2"
}

@INPROCEEDINGS{9519470,
  author={Hur, Jaewon and Song, Suhwan and Kwon, Dongup and Baek, Eunjin and Kim, Jangwoo and Lee, Byoungyoung},
  booktitle={2021 IEEE Symposium on Security and Privacy (SP)}, 
  title={DifuzzRTL: Differential Fuzz Testing to Find CPU Bugs}, 
  year={2021},
  volume={},
  number={},
  pages={1286-1303},
  doi={10.1109/SP40001.2021.00103}}

@inproceedings {281330,
author = {Timothy Trippel and Kang G. Shin and Alex Chernyakhovsky and Garret Kelly and Dominic Rizzo and Matthew Hicks},
title = {Fuzzing Hardware Like Software},
booktitle = {31st USENIX Security Symposium (USENIX Security 22)},
year = {2022},
isbn = {978-1-939133-31-1},
address = {Boston, MA},
pages = {3237--3254},
url = {https://www.usenix.org/conference/usenixsecurity22/presentation/trippel},
publisher = {USENIX Association},
month = aug
}

@misc{gadde2024fuzzwizfuzzingframework,
      title={FuzzWiz -- Fuzzing Framework for Efficient Hardware Coverage}, 
      author={Deepak Narayan Gadde and Aman Kumar and Djones Lettnin and Sebastian Simon},
      year={2024},
      eprint={2410.17732},
      archivePrefix={arXiv},
      primaryClass={cs.AR},
      url={https://arxiv.org/abs/2410.17732}, 
}

@inproceedings {291132,
author = {Chen Chen and Rahul Kande and Nathan Nguyen and Flemming Andersen and Aakash Tyagi and Ahmad-Reza Sadeghi and Jeyavijayan Rajendran},
title = {{HyPFuzz}: {Formal-Assisted} Processor Fuzzing},
booktitle = {32nd USENIX Security Symposium (USENIX Security 23)},
year = {2023},
isbn = {978-1-939133-37-3},
address = {Anaheim, CA},
pages = {1361--1378},
url = {https://www.usenix.org/conference/usenixsecurity23/presentation/chen-chen},
publisher = {USENIX Association},
month = aug
}

@INPROCEEDINGS{8587711,

  author={Laeufer, Kevin and Koenig, Jack and Kim, Donggyu and Bachrach, Jonathan and Sen, Koushik},

  booktitle={2018 IEEE/ACM International Conference on Computer-Aided Design (ICCAD)}, 

  title={RFUZZ: Coverage-Directed Fuzz Testing of RTL on FPGAs}, 

  year={2018},

  volume={},

  number={},

  pages={1-8},

  doi={10.1145/3240765.3240842}}

@inproceedings {280028,
author = {Rahul Kande and Addison Crump and Garrett Persyn and Patrick Jauernig and Ahmad-Reza Sadeghi and Aakash Tyagi and Jeyavijayan Rajendran},
title = {{TheHuzz}: Instruction Fuzzing of Processors Using {Golden-Reference} Models for Finding {Software-Exploitable} Vulnerabilities},
booktitle = {31st USENIX Security Symposium (USENIX Security 22)},
year = {2022},
isbn = {978-1-939133-31-1},
address = {Boston, MA},
pages = {3219--3236},
url = {https://www.usenix.org/conference/usenixsecurity22/presentation/kande},
publisher = {USENIX Association},
month = aug
}

@INPROCEEDINGS{surveyAutomaticAssertion,
  author={Iman, Mohammad Reza Heidari and Di Natale, Giorgio and Morin-Allory, Katell},
  booktitle={2025 IEEE 28th International Symposium on Design and Diagnostics of Electronic Circuits and Systems (DDECS)}, 
  title={A Survey on Automatic Assertion Miners}, 
  year={2025},
  volume={},
  number={},
  pages={55-60},
  doi={10.1109/DDECS63720.2025.11006673}}

@book{sutton2018reinforcement,
  title     = {Reinforcement Learning: An Introduction},
  author    = {Sutton, Richard S. and Barto, Andrew G.},
  year      = {2018},
  edition   = {2nd},
  publisher = {MIT Press},
  address   = {Cambridge, MA, USA},
  series    = {Adaptive Computation and Machine Learning}
}

@INPROCEEDINGS{mabfuzz,
  author={Gohil, Vasudev and Kande, Rahul and Chen, Chen and Sadeghi, Ahmad-Reza and Rajendran, Jeyavijayan},
  booktitle={2024 Design, Automation \& Test in Europe Conference \& Exhibition (DATE)}, 
  title={MABFuzz: Multi-Armed Bandit Algorithms for Fuzzing Processors}, 
  year={2024},
  volume={},
  number={},
  pages={1-6},
  doi={10.23919/DATE58400.2024.10546726}}

@INPROCEEDINGS{beyondRandom,
  author={Rostami, Mohamadreza and Chilese, Marco and Zeitouni, Shaza and Kande, Rahul and Rajendran, Jeyavijayan and Sadeghi, Ahmad-Reza},
  booktitle={2024 Design, Automation \& Test in Europe Conference \& Exhibition (DATE)}, 
  title={Beyond Random Inputs: A Novel ML-Based Hardware Fuzzing}, 
  year={2024},
  volume={},
  number={},
  pages={1-6},
  doi={10.23919/DATE58400.2024.10546625}}

@ARTICLE{Fuzzerfly,
  author={Rostami, Mohamadreza and Chen, Chen and Kande, Rahul and Li, Huimin and Rajendran, Jeyavijayan and Sadeghi, Ahmad-Reza},
  journal={IEEE Security \& Privacy}, 
  title={Fuzzerfly Effect: Hardware Fuzzing for Memory Safety}, 
  year={2024},
  volume={22},
  number={4},
  pages={76-86},
  doi={10.1109/MSEC.2024.3365070}}

@INPROCEEDINGS{HFL,
  author={Wu, Lichao and Rostami, Mohamadreza and Li, Huimin and Sadeghi, Ahmad-Reza},
  booktitle={2025 Design, Automation \& Test in Europe Conference (DATE)}, 
  title={{HFL}: Hardware Fuzzing Loop with Reinforcement Learning}, 
  year={2025},
  volume={},
  number={},
  pages={1-7},
  doi={10.23919/DATE64628.2025.10993080}}

@inproceedings {298140,
author = {Pallavi Borkar and Chen Chen and Mohamadreza Rostami and Nikhilesh Singh and Rahul Kande and Ahmad-Reza Sadeghi and Chester Rebeiro and Jeyavijayan Rajendran},
title = {{WhisperFuzz}: {White-Box} Fuzzing for Detecting and Locating Timing Vulnerabilities in Processors},
booktitle = {33rd USENIX Security Symposium (USENIX Security 24)},
year = {2024},
isbn = {978-1-939133-44-1},
address = {Philadelphia, PA},
pages = {5377--5394},
url = {https://www.usenix.org/conference/usenixsecurity24/presentation/borkar},
publisher = {USENIX Association},
month = aug
}

@INPROCEEDINGS{RLFuzz,
  author={Götz, Raphael and Sendner, Christoph and Ruck, Nico and Rostami, Mohamadreza and Dmitrienko, Alexandra and Sadeghi, Ahmad-Reza},
  booktitle={2025 IEEE International Symposium on Hardware Oriented Security and Trust (HOST)}, 
  title={RLFuzz: Accelerating Hardware Fuzzing with Deep Reinforcement Learning}, 
  year={2025},
  volume={},
  number={},
  pages={358-369},
  doi={10.1109/HOST64725.2025.11050051}}

@INPROCEEDINGS{ARTmine,
  author={Heidari Iman, Mohammad Reza and Jervan, Gert and Ghasempouri, Tara},
  booktitle={2024 Design, Automation \& Test in Europe Conference \& Exhibition (DATE)}, 
  title={{ART}mine: Automatic Association Rule Mining with Temporal Behavior for Hardware Verification}, 
  year={2024},
  volume={},
  number={},
  pages={1-6},
  doi={10.23919/DATE58400.2024.10546742}}

@online{cva6,
  title        = {{CVA6 RISC-V} Core},
  author       = {{OpenHW Group}},
  year         = {2025},
  url          = {https://github.com/openhwgroup/cva6},
  note         = {Accessed: 2025-08-22}
}

@online{riscvboom,
  title        = {riscv-boom GitHub Repository},
  author       = {{UC Berkeley Architecture Research}},
  year         = {2025},
  url          = {https://github.com/riscv-boom/riscv-boom},
  note         = {Accessed: 2025-08-22}
}

@online{rocketchip,
  title        = {Rocket Chip Generator},
  author       = {{CHIPS Alliance}},
  year         = {2025},
  url          = {https://github.com/chipsalliance/rocket-chip},
  note         = {Accessed: 2025-08-22}
}

@ARTICLE{HW_Trojan_ML,
  author={Hayashi, Victor Takashi and Vicente Ruggiero, Wilson},
  journal={IEEE Access}, 
  title={Hardware {T}rojan Detection in Open-Source Hardware Designs Using Machine Learning}, 
  year={2025},
  volume={13},
  number={},
  pages={37771-37788},
  doi={10.1109/ACCESS.2025.3546156}}

@article{Tehranipoor2010ASO,
  title={A Survey of Hardware Trojan Taxonomy and Detection},
  author={Mark Mohammad Tehranipoor and Farinaz Koushanfar},
  journal={IEEE Design \& Test of Computers},
  year={2010},
  volume={27},
  url={https://api.semanticscholar.org/CorpusID:206459491}
}

@ARTICLE{ieee1800uvm2020,
  author={IEEE},
  journal={IEEE Std 1800.2-2020 (Revision of IEEE Std 1800.2-2017)}, 
  title={IEEE Standard for Universal Verification Methodology Language Reference Manual}, 
  year={2020},
  pages={1-458},
  doi={10.1109/IEEESTD.2020.9195920}
}

@book{bergeron2000testbenches,
  author    = {Janick Bergeron},
  title     = {Writing Testbenches: Functional Verification of HDL Models},
  year      = {2000},
  publisher = {Kluwer Academic Publishers},
  isbn      = {978-1-4613-5012-5},
  doi       = {10.1007/978-1-4615-0302-6}
}

@book{clarke2001modelchecking,
  author    = {Edmund Clarke and Orna Grumberg and Doron Peled},
  title     = {Model Checking},
  year      = {2001},
  publisher = {MIT Press},
  isbn      = {978-0-262-03270-4}
}

@Book{HeidariImanBook2025,
  author    = {Mohammad Reza Heidari Iman},
  title     = {Advanced Techniques for Assertion-Based Verification in Hardware Designs Using Data Mining Algorithms},
  year      = {2025},
  publisher = {Springer Nature Switzerland},
  address   = {Cham},
  isbn      = {978-3-031-90409-7},
  edition   = {1}
}

@Inbook{HeidariIman2025chaptverif,
author="Heidari Iman, Mohammad Reza",
title="Automatic Generation of Assertions for Functional Verification",
bookTitle="Advanced Techniques for Assertion-Based Verification in Hardware Designs Using Data Mining Algorithms",
year="2025",
publisher="Springer Nature Switzerland",
address="Cham",
pages="27--43",
isbn="978-3-031-90410-3"
}

@INPROCEEDINGS{6233020,
  author={Repinski, Urmas and Hantson, Hanno and Jenihhin, Maksim and Raik, Jaan and Ubar, Raimund and Di Guglielmo, Giuseppe and Pravadelli, Graziano and Fummi, Franco},
  booktitle={2012 17th IEEE European Test Symposium (ETS)}, 
  title={Combining dynamic slicing and mutation operators for ESL correction}, 
  year={2012},
  volume={},
  number={},
  pages={1-6},
  doi={10.1109/ETS.2012.6233020}}

@Article{survey_ml_verif,
AUTHOR = {Ismail, Khaled A. and Ghany, Mohamed A. Abd El},
TITLE = {Survey on Machine Learning Algorithms Enhancing the Functional Verification Process},
JOURNAL = {Electronics},
VOLUME = {10},
YEAR = {2021},
NUMBER = {21},
ARTICLE-NUMBER = {2688},
ISSN = {2079-9292},
DOI = {10.3390/electronics10212688}
}

@Article{electronics13010120,
AUTHOR = {Chang, Yiyang and Liu, Yiming and Peng, Chong and Guo, Jiarui and Zhao, Yi},
TITLE = {Design of a Configurable Five-Stage Pipeline Processor Core Based on RV32IM},
JOURNAL = {Electronics},
VOLUME = {13},
YEAR = {2024},
NUMBER = {1},
ARTICLE-NUMBER = {120},
URL = {https://www.mdpi.com/2079-9292/13/1/120},
ISSN = {2079-9292},
DOI = {10.3390/electronics13010120}
}

@INPROCEEDINGS{Iman_2024,
  author={Iman, Mohammad Reza Heidari and Ahmadi-Pour, Sallar and Drechsler, Rolf and Ghasempouri, Tara},
  booktitle={2024 IEEE Nordic Circuits and Systems Conference (NorCAS)}, 
  title={Processor Vulnerability Detection with the Aid of Assertions: {RISC-V} Case Study}, 
  year={2024},
  volume={},
  number={},
  pages={1-7},
  doi={10.1109/NorCAS64408.2024.10752460}}

@Inbook{HeidariIman2025chaptsec,
author="Heidari Iman, Mohammad Reza",
title="Automatic Generation of Assertions for Security Verification",
bookTitle="Advanced Techniques for Assertion-Based Verification in Hardware Designs Using Data Mining Algorithms",
year="2025",
publisher="Springer Nature Switzerland",
address="Cham",
pages="69--93",
isbn="978-3-031-90410-3",
doi="10.1007/978-3-031-90410-3_6",
url="https://doi.org/10.1007/978-3-031-90410-3_6"
}

@INPROCEEDINGS{RostamiIOLTS,
  author={Rostami, Hossein and Hosseini, Mostafa and Azarpeyvand, Ali and Iman, Mohammad Reza Heidari and Ghasempouri, Tara},
  booktitle={2024 IEEE 30th International Symposium on On-Line Testing and Robust System Design (IOLTS)}, 
  title={Automatic High Functional Coverage Stimuli Generation for Assertion-based Verification}, 
  year={2024},
  volume={},
  number={},
  pages={1-7},
  doi={10.1109/IOLTS60994.2024.10616069}}

@Inbook{HeidariIman2025MinimizationChapt,
author="Heidari Iman, Mohammad Reza",
title="Automatic Evaluation and Minimization of Assertions",
bookTitle="Advanced Techniques for Assertion-Based Verification in Hardware Designs Using Data Mining Algorithms",
year="2025",
publisher="Springer Nature Switzerland",
address="Cham",
pages="45--67",
isbn="978-3-031-90410-3",
doi="10.1007/978-3-031-90410-3_5",
url="https://doi.org/10.1007/978-3-031-90410-3_5"
}

@INPROCEEDINGS{IMMizerDSD2022,
  author={Heidari Iman, Mohammad Reza and Raik, Jaan and Jervan, Gert and Ghasempouri, Tara},
  booktitle={2022 25th Euromicro Conference on Digital System Design (DSD)}, 
  title={{IMM}izer: An Innovative Cost-Effective Method for Minimizing Assertion Sets}, 
  year={2022},
  volume={},
  number={},
  pages={671-678},
  doi={10.1109/DSD57027.2022.00095}}

@INPROCEEDINGS{9599865,
  author={Heidari Iman, Mohammad Reza and Raik, Jaan and Jenihhin, Maksim and Jervan, Gert and Ghasempouri, Tara},
  booktitle={2021 IEEE Nordic Circuits and Systems Conference (NorCAS)}, 
  title={A Methodology for Automated Mining of Compact and Accurate Assertion Sets}, 
  year={2021},
  volume={},
  number={},
  pages={1-7},
  doi={10.1109/NorCAS53631.2021.9599865}}

@article{HEIDARIIMAN2023104773,
title = {An automated method for mining high-quality assertion sets},
journal = {Microprocessors and Microsystems},
volume = {97},
pages = {104773},
year = {2023},
issn = {0141-9331},
doi = {https://doi.org/10.1016/j.micpro.2023.104773},
url = {https://www.sciencedirect.com/science/article/pii/S0141933123000194},
author = {Mohammad Reza {Heidari Iman} and Jaan Raik and Maksim Jenihhin and Gert Jervan and Tara Ghasempouri}
}

@misc{TheEmergenceOfHWFuzzing,
      title={The Emergence of Hardware Fuzzing: A Critical Review of its Significance}, 
      author={Raghul Saravanan and Sai Manoj Pudukotai Dinakarrao},
      year={2024},
      eprint={2403.12812},
      archivePrefix={arXiv},
      primaryClass={cs.CR},
      url={https://arxiv.org/abs/2403.12812}, 
}

@article{iman2026automatic,
  title={Automatic assertion mining in assertion-based verification: Techniques, challenges, and future directions},
  author={Iman, Mohammad Reza Heidari and Di Natale, Giorgio and Morin-Allory, Katell},
  journal={arXiv preprint arXiv:2601.02248},
  year={2026}
}

@INPROCEEDINGS{11257462,
  author={Heidari Iman, Mohammad Reza and Drechsler, Rolf and Jha, Chandan Kumar and Azarpeyvand, Ali and Ghasempouri, Tara and Imtiaz, Sharjeel and Raik, Jaan and Germiniani, Samuele and Nicoletti, Daniele and Pravadelli, Graziano and Di Natale, Giorgio},
  booktitle={2025 IEEE International Symposium on Defect and Fault Tolerance in VLSI and Nanotechnology Systems (DFT)}, 
  title={Special Session Paper: Application of Functional Verification Techniques in Hardware Trust}, 
  year={2025},
  volume={},
  number={},
  pages={1-8},
  doi={10.1109/DFT66274.2025.11257462}}

@ARTICLE{11595843,
  author={Zuccalà, Damiano and Iman, Mohammad Reza Heidari and Daveau, Jean-Marc and Roche, Philippe and Morin-Allory, Katell},
  journal={IEEE Transactions on Computer-Aided Design of Integrated Circuits and Systems}, 
  title={A Novel Formal Fault Injection Methodology for Control-Flow Dominated Digital Blocks}, 
  year={2026},
  volume={},
  number={},
  pages={1-1},
  doi={10.1109/TCAD.2026.3710633}}

@inproceedings{10.1145/3742875.3754691,
author = {Zuccala, Damiano and Hon, Samuel and Iman, Mohammad Reza Heidari and Daveau, Jean-Marc and Roche, Philippe and Morin-Allory, Katell},
title = {Formal Analysis of Fault Propagation in Complex Digital Systems},
year = {2026},
isbn = {9798400719943},
publisher = {Association for Computing Machinery},
address = {New York, NY, USA},
url = {https://doi.org/10.1145/3742875.3754691},
doi = {10.1145/3742875.3754691},
booktitle = {Proceedings of the International Symposium on Formal Methods and Models for System Design},
pages = {67–71},
numpages = {5},
location = {Taipei, Taiwan},
series = {MEMOCODE '25}
}

@INPROCEEDINGS{10546519,
  author={Roberts, Andrew and Heidari Iman, Mohammad Reza and Bellone, Mauro and Ghasempouri, Tara and Raik, Jaan and Maennel, Olaf and Hamad, Mohammad and Steinhorst, Sebastian},
  booktitle={2024 Design, Automation \& Test in Europe Conference \& Exhibition (DATE)}, 
  title={{ADA}ssure: Debugging Methodology for Autonomous Driving Control Algorithms}, 
  year={2024},
  volume={},
  number={},
  pages={1-6},
  doi={10.23919/DATE58400.2024.10546519}}

@INPROCEEDINGS{8956251,
  author={Liakos, Konstantinos G and Georgakilas, Georgios K and Moustakidis, Serafeim and Karlsson, Patrik and Plessas, Fotis C},
  booktitle={2019 Panhellenic Conference on Electronics \& Telecommunications (PACET)}, 
  title={Machine Learning for Hardware Trojan Detection: A Review}, 
  year={2019},
  volume={},
  number={},
  pages={1-6},
  doi={10.1109/PACET48583.2019.8956251}}
\endgroup

\vspace{12pt}


\end{document}